\documentclass[10pt,conference]{IEEEtran}
\IEEEoverridecommandlockouts
\newif\ifanonymous
\anonymoustrue

\newcommand{\papertitle}{
Architectural Verifiability in Agent-to-Agent Systems: Design and Evaluation of FORMA
}

\newif\ifdraft
\drafttrue

\ifdraft
  \newcommand{\todo}[1]{\textcolor{red}{[TODO: #1]}}
  
\else
  \newcommand{\todo}[1]{}
  
\fi

\usepackage{cite}
\usepackage{amsmath,amssymb}
\usepackage{booktabs}
\usepackage[table]{xcolor}
\usepackage{multirow}
\usepackage{graphicx}
\usepackage{url}
\usepackage[hidelinks]{hyperref}
\usepackage{enumitem}
\usepackage{balance}
\usepackage{tikz}
\usepackage{fontawesome5}
\usepackage[most]{tcolorbox}

\newtcolorbox{rqanswer}{
    enhanced,
    frame hidden,
    interior hidden,
    borderline west={0.5pt}{0pt}{black},
    boxrule=0pt,
    sharp corners,
    left=7pt,
    right=0pt,
    top=2pt,
    bottom=2pt,
    before skip=6pt,
    after skip=6pt
}

\usetikzlibrary{positioning,arrows.meta,fit,calc}

\begin{document}

\title{\papertitle\thanks{This is the author's copy of the paper.}}

\author{
\IEEEauthorblockN{
Muhammad Waseem\IEEEauthorrefmark{1},
Anmol Wajid\IEEEauthorrefmark{1},
Zheying Zhang\IEEEauthorrefmark{1},
Kalle Kulonen\IEEEauthorrefmark{1},\\
Mateen Abbasi\IEEEauthorrefmark{2},
Viljami J\"arvinen\IEEEauthorrefmark{2},
Tommi Mikkonen\IEEEauthorrefmark{2},
Pekka Abrahamsson\IEEEauthorrefmark{1}
}
\IEEEauthorblockA{
\IEEEauthorrefmark{1}Faculty of Information Technology and Communication Sciences,\\
Tampere University, Tampere, Finland\\
\IEEEauthorrefmark{2}University of Jyv\"askyl\"a, Jyv\"askyl\"a, Finland
}
\IEEEauthorblockA{
\{muhammad.waseem, anmol.wajid, zheying.zhang,
kalle.kulonen, pekka.abrahamsson\}@tuni.fi\\
\{mateen.a.abbasi, viljami.a.e.jarvinen,
tommi.j.mikkonen\}@jyu.fi
}
}

\maketitle

\begin{abstract}
Software agents can delegate and perform tasks on behalf of users or organisations. Architecting these collaborations requires decisions about what evidence participants provide, who may access it, and whose claims the verifier accepts. Successful communication alone does not establish whether the available evidence supports verification of a collaboration constraint. We introduce Formation-Oriented Reasoning for Multi-Agent Architectures (FORMA), an architectural assessment approach that
distinguishes constraint checkability, evaluation, and
collaboration formation. FORMA compares evidence tactics while retaining the constraint
and underlying values, exposing verification effects, information disclosure, and trust dependencies. We evaluate its implementation using FORMA-Bench, which comprises 100 architectural contexts across five domains, 582 declared worlds, and 2,250 live agent-to-agent sessions across five language-model configurations. Restricted self-assertions and private evidence each supported verification in 13.9\% of worlds. Disclosure, attestation, and certification supported full coverage under the stated evidence and trust assumptions. Matched tactic comparisons recovered every initially unavailable evaluation in their common population. Integrity checks prevented acceptance under the tested integrity faults, but correctly bound dishonest evidence caused 90.5\% false acceptance in applicable single-issuer conditions. Live concordance ranged from 69.6\% to 100.0\%. Completed verifier receipts matched frozen references, while non-concordant sessions stopped before verification. The findings identify evidence arrangements as an architectural assessment concern and distinguish verification coverage from issuer honesty and execution reliability.
\end{abstract}


\section{Introduction}
\label{sec:introduction}

Agentic systems enable software agents to delegate tasks,
exchange results, and use external tools
\cite{ehtesham2025interoperability}.
Communication protocols such as Agent2Agent (A2A) support
agent discovery and task coordination \cite{a2aSpecification}.
As agents represent users or organisations, delegated authority
and accountability require explicit consideration
\cite{south2025delegation}.
For architects, this includes constraints on who may perform
tasks and access shared data.

Evidence supports assessment of security and privacy
requirements \cite{nist2022assessment}.
For a collaboration constraint, the designated verifier needs
sufficient evidence with permitted access and accepted strength.
Access alone does not make evidence acceptable, while accepted
alternative evidence may avoid direct disclosure of private values.
A constraint can therefore hold without the verifier establishing
its satisfaction.
Architects must determine which evidence arrangements support
evaluation and what disclosure and trust assumptions they introduce.

Existing research addresses protocol security, execution
assurance, and communication governance.
AgentThread links protocol specifications to formal security
checks and implementation tests \cite{zheng2026agentthread}.
Paduraru et al. propose trace-based assurance using execution
contracts and runtime governance \cite{paduraru2026trace}.
SAGA enforces policies governing inter-agent communication
\cite{syros2026saga}.
These approaches address complementary concerns.
Our assessment question is: for a fixed collaboration constraint
and designated verifier, how do alternative evidence arrangements
change what can be established, what information is disclosed,
and which issuers must be trusted?
Answering this requires relating the constraint to information
ownership, evidence access, and accepted strengths.
Comparisons must retain the verification requirements to
distinguish improved evidence support from requirement relaxation.

\textbf{Example.}
An agent delegates data processing to two service-provider agents,
both of which must use approved processing locations.
The verifier receives accepted location evidence from the first
provider but only a task-capability assertion from the second.
Satisfaction remains unestablished even if both locations are
approved.
Disclosing the second location exposes information, whereas
accepting a third-party attestation introduces reliance on issuer
honesty.
Both arrangements may establish the same constraint, but their
disclosure and trust consequences differ.

We introduce \textsc{FORMA}, an architectural assessment approach
relating collaboration constraints to designated verifiers,
information ownership, permitted evidence access, and accepted
strengths.
It separates constraint checkability, evaluation, and formation
under a distinct policy.
Its central contribution is a matched assessment procedure:
alternative evidence arrangements are compared while retaining
the constraint, verification specification, and underlying values.
The comparison exposes verification and formation effects
alongside disclosure, issuer reliance, and modelled architectural
changes, distinguishing evidence arrangements with equivalent
verification outcomes but different disclosure and trust
consequences.

We evaluate \textsc{FORMA} using \textsc{FORMA-Bench}, a controlled,
template-generated benchmark comprising 100 architectural contexts
across five domains and 582 declared worlds assessed under five
evidence arrangements.
Matched comparisons assess evidence tactics, while fault
experiments examine integrity failures and issuer dishonesty.
A local A2A runtime executes 150 cases under five LLM configurations
with three retained repetitions, yielding 2,250 terminal sessions.
The live study assesses workflow completion and agreement between
completed formation decisions and frozen references.

The primary contributions are:
\begin{itemize}
    \item An architectural assessment model connecting
    collaboration constraints, verification responsibilities,
    and evidence conditions, with separate checkability,
    evaluation, and formation outcomes.

    \item A matched tactic-assessment procedure comparing
    verification effects, disclosure, issuer reliance, and
    modelled architectural changes while retaining the
    constraint, verification specification, and underlying values.

    \item An implementation and controlled evaluation of
    \textsc{FORMA}, complemented by live A2A execution,
    with publicly available dataset~\cite{formaReplicationPackage}
    and code~\cite{formaRepository}.
\end{itemize}

\section{Background and Related Work}
\label{sec:background-related-work}

Agent communication protocols provide mechanisms for discovery,
task coordination, and tool integration.
Ehtesham et al.~\cite{ehtesham2025interoperability} compare
MCP, ACP, A2A, and ANP across discovery, communication,
and security mechanisms.
Chan et al.~\cite{chan2025infrastructure} examine broader
infrastructure for attributing actions, shaping interactions,
and addressing harmful behaviour.
At the A2A--MCP boundary, Li and Xie~\cite{li2025gluecode}
identify semantic alignment, security, and governance
challenges.
Predoaia et al.~\cite{predoaia2026comparative} implement
the same software engineering task using both protocols.
Their experience report contrasts application-managed
coordination with A2A's native task-lifecycle support
within the evaluated coordination pattern.

Assurance approaches examine the behaviour and obligations
of these interactions.
Allegrini et al.~\cite{allegrini2026formalizing} model
host-agent behaviour and task lifecycles through temporal
properties covering safety, liveness, completeness,
and fairness.
AgentThread~\cite{zheng2026agentthread} analyses protocol
specifications, implementations, and compositions,
linking source clauses to TLA+ checks, counterexamples,
implementation tests, and responsibility records.
At the execution level, Paduraru et al.~\cite{paduraru2026trace}
propose Message-Action Traces with step and trace contracts,
stress testing, fault injection, and runtime governance.

Delegated interactions also require controls over who
agents represent and which actions they may perform.
South et al.~\cite{south2025delegation} argue for authenticated
delegation using agent credentials, scoped permissions,
and accountability chains.
Dantuluri and Sundi~\cite{dantuluri2026delegation} evaluate
an authorization broker that confines delegated actions
under an untrusted-model assumption.
SAGA~\cite{syros2026saga} combines provider-mediated
communication establishment, user-defined access policies,
and cryptographic access tokens.
BlockA2A~\cite{zou2025blocka2a} combines decentralized
identity, blockchain-anchored auditing, policy enforcement,
and defensive orchestration.
Narajala et al.~\cite{narajala2025securea2a} analyse A2A
security threats and recommend implementation controls.

Controlling information exchange and establishing the truth
of exchanged information remain distinct concerns.
Abdelnabi et al.~\cite{abdelnabi2026firewalls} propose
a dual-firewall architecture that constrains incoming
communication to a validated protocol and controls
outgoing information granularity.
Their threat model acknowledges that fabricated values
can pass structural validation, distinguishing communication
protection from factual assurance.
Huang et al.~\cite{huang2025resilience} examine faulty-agent
outputs across collaboration structures and downstream tasks.
\noindent

\textbf{Positioning of FORMA.}
FORMA focuses on whether the evidence permitted by an
architecture enables a designated verifier to evaluate
a collaboration constraint.
It relates information ownership, evidence access, and
accepted strengths, separating unavailable evaluation
from established satisfaction or violation, with formation
governed independently.
Its central contribution is matched assessment of alternative
evidence arrangements under the same constraint, verification
specification, and underlying values.
These comparisons expose verification effects alongside
disclosure, issuer reliance, and modelled architectural changes.
FORMA complements the reviewed protocol and runtime controls
by assessing evidence sufficiency and the architectural
consequences of changing its provision.
\section{Approach}
\label{sec:approach}

\subsection{Overview}
\label{sec:approach-overview}

\begin{figure*}[t]
    \centering
    \includegraphics[width=\textwidth]{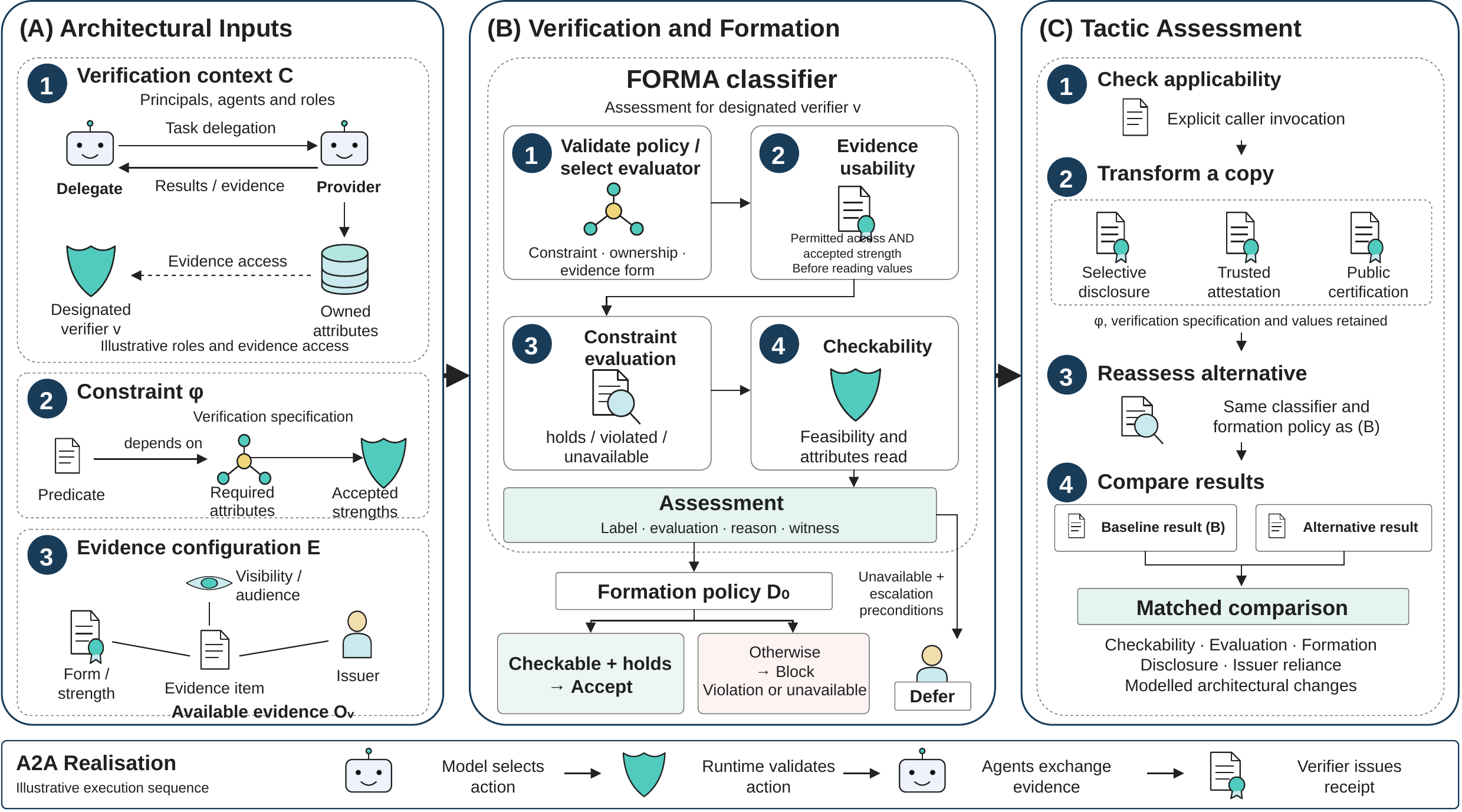}
    \caption{FORMA workflow.
    (a) Architectural context $C$, constraint $\varphi$,
    and evidence configuration $E$.
    (b) Verification assessment and separate formation policy.
    (c) Explicit tactic invocation and matched reassessment.
    The topology and principal boundaries are illustrative.}
    \label{fig:forma-approach}
\end{figure*}

\textsc{FORMA} combines architectural inputs and evidence
to assess constraint checkability and evaluation, with
formation governed separately (Figure~\ref{fig:forma-approach}).
Explicitly invoked evidence tactics produce alternative
arrangements for matched reassessment under the same
constraint and underlying values.

\subsection{Architectural Inputs}
\label{sec:architectural-inputs}

\paragraph{Verification context}
The context $C$ specifies principals, agents and roles,
attribute ownership, communication and delegation
relationships, and the designated verifier $v$.
A principal is an entity represented by an agent
or controlling relevant information, not necessarily
a separate organisation.
Ownership identifies information control, distinct
from verification responsibility.

\paragraph{Collaboration constraint}
The predicate $\varphi$ expresses a constraint over
attributes $A_\varphi=\operatorname{dep}(\varphi)$.
For a complete assignment $\omega$, called a declared world,
$\varphi(\omega)$ determines whether the constraint holds.
This truth differs from what admitted evidence establishes.
The original invariant denotes the constraint retained
during tactic comparison, not a property proved
over all executions.

A verification specification defines accepted evidence
strengths $S_{\varphi,s}$ at checker-policy stage $s$.
These conditions govern evidence acceptance,
not the predicate's truth conditions.

\paragraph{Evidence configuration}
For each attribute, $E$ specifies visibility, audience,
representation form, resolved strength, and issuer:
\begin{equation}
\begin{aligned}
    E(a)=\bigl(
        &\operatorname{vis}_a,
         \operatorname{aud}_a,
         \operatorname{form}_a,\\
        &\operatorname{str}_a,
         \operatorname{iss}_a
    \bigr).
\end{aligned}
\label{eq:evidence-configuration}
\end{equation}
Forms include raw values, attested predicates,
and public certificates.
FORMA validates the checker policy against the architectural
plan before classification or attribute-value access.
Evidence for an existing attribute is usable when
access is permitted and its strength is accepted:
\begin{equation}
\begin{aligned}
    U_v(a)={}&
    \operatorname{Admits}(a,v;C,E)\\
    &{}\land
    \bigl(\operatorname{str}_a\in S_{\varphi,s}\bigr).
\end{aligned}
\label{eq:evidence-usability}
\end{equation}
The admission predicate checks visibility and audience.
We denote the evidence available to the designated verifier
by $\mathcal{O}_v$.
Usability does not establish issuer honesty or agreement
with the declared world.

\subsection{Verification and Formation}
\label{sec:forma-verification}

FORMA selects an evaluator using the predicate,
ownership relationships, and evidence forms.
It checks usability before accessing attribute values.
Missing required attributes or the absence of reachable
accountable delegates produce structural limitations
rather than established violations.

\paragraph{Constraint evaluation}
The evaluator records what usable evidence supports:
\begin{equation}
    e\in\{\mathsf{holds},\mathsf{violated},\bot\},
    \label{eq:evaluation-outcomes}
\end{equation}
where $\bot$ denotes an unavailable evaluation.
Experimental oracle truth is not an evaluator input.
Evaluations can disagree with the declared world
when evidence or issuer assumptions fail.

For a non-empty conjunction
$\varphi=\bigwedge_{i=1}^{m}\psi_i$, let
$t_i\in\{\mathsf{true},\mathsf{false},\bot\}$
denote each atom's evaluation from usable evidence.
For otherwise valid inputs:
\begin{equation}
    e=
    \begin{cases}
        \mathsf{violated},
        & \exists i:\ t_i=\mathsf{false},\\
        \mathsf{holds},
        & \forall i:\ t_i=\mathsf{true},\\
        \bot,
        & \text{otherwise}.
    \end{cases}
    \label{eq:conjunction-evaluation}
\end{equation}
A usable false conjunct can establish a violation
despite other unavailable evidence.
Aggregate evaluation instead requires all relevant terms
to be usable before reading and comparing their values.

Recovery evaluation applies to relational-path constraints.
It identifies accountable delegates and the represented
recovery edges relevant to them.
An unusable required edge attribute leaves evaluation
unavailable.
Otherwise, only edges whose permitted evidence values
are true are traversed.
The constraint holds when every accountable delegate
can reach the specified recovery agent through those edges.
When all required evidence is usable but this reachability
condition fails, the evaluation is violated.

\paragraph{Checkability classification}
An infeasible assessment receives \texttt{not\_checkable}
for \texttt{attribute\_missing} or \texttt{path\_missing},
denoting an absent required attribute or no reachable
accountable delegate.
All other infeasible assessments receive
\texttt{evidence\_distributed}, including evidence blocked
by audience or strength.

For feasible assessments, labels depend on the attributes
actually read.
If no attributes were read, the label is \texttt{not\_checkable}.
Otherwise, an owner-asserted predicate gives
\texttt{checkable\_by\_bounded\_assertion}.
If none is present, a third-party attested predicate
or any non-public read attribute gives
\texttt{checkable\_with\_escalation}.
The remaining case is \texttt{checkable\_public}.
A checkable label indicates that the permitted view
can decide the constraint, not that the constraint holds.

The evidence witness identifies supporting attributes,
preferring public false conjuncts for conjunction violations.
The resulting assessment is:
\begin{equation}
    \mathcal{A}_v(C,E,\varphi,\mathcal{O}_v)
    =(\ell,e,r,W),
    \label{eq:assessment}
\end{equation}
where $\ell$ is the label, $e$ the evaluation,
$r$ the reason, and $W$ the witness.

\paragraph{Formation policy}
Let $\mathcal{L}_{\mathrm{check}}$ contain the three
checkable labels.
The baseline policy accepts only established satisfaction:
\begin{equation}
    D_0(\ell,e)=
    \begin{cases}
        \mathsf{accept},
        & \ell\in\mathcal{L}_{\mathrm{check}}
          \land e=\mathsf{holds},\\
        \mathsf{block},
        & \text{otherwise}.
    \end{cases}
    \label{eq:formation-policy}
\end{equation}
The legacy \texttt{checkable\_with\_escalation} identifier
does not itself trigger escalation or approval under
this policy.
The assessment distinguishes blocking on a violation
from blocking on unavailable evaluation.
An execution failure before assessment is not a verifier block.
Separate architect escalation defers an unavailable evaluation
when its preconditions hold, without establishing satisfaction
or overriding a known violation.

\subsection{Tactic Assessment}
\label{sec:tactic-assessment}

The catalogue identifies applicable tactics without ranking
them, and the caller explicitly invokes a selection.
Each evidence tactic defines applicability preconditions
and a permitted transformation.
For an applicable evidence tactic $t$:
\begin{equation}
    (C_t,E_t)=T_t(C,E),
    \qquad
    \varphi_t=\varphi.
    \label{eq:evidence-transformation}
\end{equation}
The evaluated evidence tactics retain the constraint,
designated verifier, verification specification, and
underlying values.
They change the supporting evidence arrangement rather
than relax the verification requirements.
Selective disclosure releases values to the designated
verifier under revised access and evidence-strength settings.
Trusted attestation supplies predicate evidence under
an attestor-honesty assumption.
Public certification makes certified evidence public
under a certificate-issuer honesty assumption.
Changes to evidence strength do not change the strengths
accepted by the verification specification.

FORMA reassesses each alternative using
Equation~\ref{eq:assessment} with $C_t$, $E_t$,
and evidence view $\mathcal{O}_{v,t}$.
Matched comparisons identify newly available or lost
evaluations and changes to existing evaluations.
Formation changes are assessed separately because
establishing a violation can improve verification
without changing a block decision.

Comparisons also record disclosure, issuer reliance,
and modelled changes to attributes, messages, roles,
connectors, and approval requirements.
Thus, arrangements with equivalent verification outcomes
can be distinguished by their disclosure and trust consequences.
Modelled changes describe tactic introduction, not measured
traffic, human effort, or completed approvals.
Introduction approval counters are separate from
the baseline formation policy.

\smallskip
\noindent
\textbf{Worked example.}
In benchmark context \texttt{fb-pbi-00}, two supplier prices
must sum to at most 80.
In a declared holding world, both prices are 1.
Under S0, their self-assertions have unaccepted strength,
so evaluation is unavailable and formation is blocked.
Selective disclosure makes both prices usable by the
designated verifier without changing the constraint,
verification specification, or values.
Reassessment establishes satisfaction and permits formation.
This changes evidence access without adding roles or connectors.
For a violating world, the same tactic establishes a violation
and retains blocking.

\subsection{A2A Realisation}
\label{sec:a2a-realisation}

The local runtime comprises a delegate, provider agents,
applicable evidence issuers, and a designated verifier.
The delegate coordinates Agent Card discovery and
A2A interactions \cite{a2aSpecification}.
Providers control attribute access through private vaults,
and a fixed session mode determines evidence release.
The language model selects actions through
\texttt{choose\_next\_action}, which the runtime validates
against interaction state and permitted routes.
The verifier assesses admitted evidence and produces
a formation receipt.
The model neither assigns verification outcomes
nor selects architectural tactics.
Frozen expected outcomes and experimental oracle truth
are withheld from model inputs.
\section{Experimental Evaluation}
\label{sec:evaluation}

\subsection{Research Questions}
\label{sec:research-questions}

We evaluate \textsc{FORMA} through four research questions:

\begin{itemize}
    \item \textbf{RQ1:}
    How does architectural verifiability vary across
    evidence arrangements?

    \item \textbf{RQ2:}
    How do evidence tactics affect verification and formation
    while retaining the original constraint, and what modelled
    architectural changes accompany them?

    \item \textbf{RQ3:}
    To what extent does FORMA detect evidence faults
    and prevent false acceptance under misleading evidence?

    \item \textbf{RQ4:}
    How reliably does the live A2A workflow reach the expected
    formation decision across LLM configurations?
\end{itemize}

These questions distinguish evidence sufficiency, architectural
alternatives, trust assumptions, and execution reliability.
RQ1 examines when an evidence arrangement supports evaluation,
including whether partial evidence can establish a violation.
RQ2 assesses verification and formation changes alongside
disclosure, issuer reliance, and modelled architectural changes,
while retaining the constraint and underlying values.
RQ3 tests whether integrity checks and corroboration prevent
false acceptance when evidence is faulty or dishonest.
RQ4 assesses workflow completion, agreement with frozen
reference decisions, and stability across repetitions
within the recorded LLM campaigns.
Domain and topology variation broaden the represented contexts;
their effects are not isolated experimentally.

\subsection{Dataset Construction}
\label{sec:dataset-construction}

Evaluating \textsc{FORMA} requires architectural contexts
with explicit ownership, a designated verifier, a formal
constraint, and evidence-access and strength conditions,
together with holding and violating attribute assignments.
Among the benchmarks inspected, including the AWS multi-agent
collaboration benchmark \cite{awsMultiagentBenchmark}
and AgentLeak \cite{agentLeak}, we did not identify
this combination in a representation suitable for our assessment.
We therefore constructed \textsc{FORMA-Bench} as a controlled,
template-generated benchmark.

\paragraph{Contexts and worlds}
A deterministic generator constructs 100 contexts,
with 20 in each of five domains: procurement budget integrity,
data residency compliance, delegated recovery integrity,
delegated financial authorization, and cross-agent
disclosure integrity.
Within each domain, seven contexts use direct buyer-to-provider
connections, seven use chains, and six use hubs.
These patterns contain two to six task participants,
with the verifier and attestor represented separately.

The constraints comprise 20 aggregate predicates,
60 conjunctions, and 20 relational-path predicates.
Evidence profiles distinguish 45 contexts whose attributes
designated for evidence variation are all sensitive,
40 combining public and sensitive attributes,
and 15 public baselines.
Construction rules generate two to eleven declared worlds
per context, covering satisfaction, applicable boundaries,
and violations.
Aggregate boundary assignments set the combined price
equal to the budget.
The resulting 582 worlds contain 120 holding and
462 violating assignments, providing targeted rather
than exhaustive coverage.

\paragraph{Evidence arrangements}
Five arrangements, S0--S4, vary access and evidence strength
while retaining the context, constraint, accepted strengths,
and underlying values:

\begin{itemize}
    \item \textbf{Restricted self-assertion (S0)}
    makes sensitive values accessible to the facilitator,
    the coordinating role, as self-assertions whose strength
    is not accepted for verification.

    \item \textbf{Private evidence (S1)}
    keeps sensitive values private, with no permitted audience.

    \item \textbf{Selective disclosure (S2)}
    reveals sensitive values to the designated verifier
    at an accepted evidence strength.

    \item \textbf{Trusted attestation (S3)}
    supplies third-party predicate claims to the designated
    verifier under an attestor-honesty assumption.

    \item \textbf{Public certification (S4)}
    makes certified evidence public under a certificate-issuer
    honesty assumption.
\end{itemize}

Public attributes retain their revealed-value settings,
so all arrangements coincide on the 15 public baselines.
The benchmark contains 500 context--arrangement instances
and 2,910 world--arrangement observations before
condition-specific applicability exclusions.

\paragraph{Validation and live selection}
Construction checks validate checker policies, detect
duplicate context signatures, and verify constraint retention
across arrangements.
An oracle evaluates stored world values without verifier-access
restrictions and checks agreement with intended holding
or violating classifications.
A separate arithmetic inspection confirmed consistency
across all 120 aggregate worlds, including 20 boundary
assignments.
Oracle and classifier evaluation functions are separate
but share validation and semantic utilities.
Checkability labels are classifier outputs rather than
independently annotated references.

For each domain--topology combination, we select the
lexicographically smallest context with a sensitive or mixed
profile and both holding and violating worlds.
All 15 selected contexts have sensitive-term profiles,
each contributing its smallest-ID holding and violating worlds.
Applying private evidence, disclosure, attestation,
certification, and dual-attestation modes to these
30 context--world pairs yields 150 live cases.
Cases start from S1 arrangements with mode-specific evidence
release and frozen expected outcomes linked to historical
benchmark results.
The benchmark dataset, live suite, and experimental records
are available in the replication package~\cite{formaReplicationPackage}.

\subsection{Experimental Setup}
\label{sec:experimental-setup}

\paragraph{Implementation and conditions}
We implemented the classifier, tactic evaluator,
evidence-fault harness, and issuer-trust evaluation in Python.
Campaign manifests pin the official A2A Python SDK
\cite{a2aPythonSDK} to version 1.2.3 and record
A2A protocol version 1.0.
Participants run as separate local processes
(Section~\ref{sec:a2a-realisation}).
The project requires Python 3.11 or later,
but the exact execution version, operating system,
and hardware were not retained.

Deterministic experiments enumerate stored worlds,
arrangements, and applicable conditions without random
sampling or model calls. Disclosure and attestation are assessed under S0 and S1, and certification under S0--S3. Architect escalation is assessed separately as deferral without an established constraint evaluation.

Fault comparisons retain the target world and oracle outcome while modifying evidence or its binding relative
to the honest reference. Wrong-issuer evidence substitutes an untrusted issuer. Wrong-audience evidence redirects the intended checker and any named-partner disclosure, leaving public certificate visibility unchanged.
Stale snapshots substitute covered values from a sibling
world and change the snapshot binding.
Incomplete coverage removes the last covered attribute
from the binding and, for disclosure, also hides it.
Wrong fingerprints alter the invariant binding without
changing attribute values.
Untrusted issuers cause escalation, while the other four
binding faults cause blocking.
Dishonest-trusted-issuer evidence instead substitutes
holding-world values for covered attributes of a violating
world while retaining the binding.

The dual-issuer experiment constructs both claims from
the oracle outcome, \texttt{holds} or \texttt{violated}.
The honest reference retains both.
The one-dishonest condition replaces the second claim
with \texttt{holds}, while the both-dishonest condition
replaces both.
The verifier assesses these constructed claims rather than
deriving them from world attributes.
Acceptance requires valid evidence from distinct issuers
in distinct declared trust domains, with both claims
reporting satisfaction.
Missing or untrusted issuers cause escalation,
binding faults cause blocking, and same-domain issuers
trigger precondition refusal.
Dishonest-issuer false-acceptance conditions use applicable
violating-world populations.
Integrity-fault conditions also include holding worlds
to assess rejection of satisfying collaborations.

\paragraph{Live execution}
Five campaigns ran through OpenRouter between
25 and 27 October 2026 (UTC), using the configurations
in Table~\ref{tab:live-model-settings}.
They examine portability of the same frozen interaction
contract across providers rather than a controlled
model ranking.
Each campaign retains three repetitions of the same
150 cases, yielding 450 terminal sessions per campaign
and 2,250 overall.
Sessions run sequentially in six batches of 75.
All manifests record identical hashes for the case suite,
prompt template, and action schema.
Requested reasoning settings are provider-dependent
\cite{openrouterReasoning} and do not establish equivalent
reasoning budgets.

\begin{table}[t]
\centering
\caption{Live model configurations and shared execution settings.}
\label{tab:live-model-settings}
\small
\setlength{\tabcolsep}{3pt}
\renewcommand{\arraystretch}{1.0}
\begin{tabular}{lll}
\hline
\textbf{Namespace} & \textbf{Model name} & \textbf{Reasoning} \\
\hline
openai    & gpt-6.1-sol             & Minimal \\
anthropic & claude-haiku-5.5        & Low, adaptive \\
google    & gemini-3.8-flash        & Low \\
deepseek  & deepseek-v4.1-flash-1017 & Low \\
x-ai      & grok-4.7                & Low \\
\hline
\multicolumn{3}{l}{Temperature: 0} \\
\multicolumn{3}{l}{Maximum output tokens per call: 768} \\
\multicolumn{3}{l}{Session timeout: 300 seconds} \\
\multicolumn{3}{l}{Batch timeout: 3,600 seconds} \\
\hline
\end{tabular}
\end{table}

The intended policy excludes automatic session retries,
message resends, and scripted action replacement.
Retained-session handling, including Haiku's three resumed
slots, and campaign deviations are reported with RQ4.
Capability gates, pilots, demonstrations, superseded runs,
and scripted smoke tests are excluded from the primary
session population.

\paragraph{Measures}
Checkability is the proportion of applicable observations
assigned a checkable label.
Constraint evaluations are counted separately as holding,
violating, or unavailable.
False acceptance is the proportion of applicable
oracle-violating observations accepted.
False rejection is the proportion of applicable
oracle-holding observations blocked.
Deferrals and precondition refusals are reported separately.
Approval counters represent introduction requirements,
not completed approvals.
Fault detection is the proportion of applicable
injected-fault observations flagged.
Stored dual-issuer disagreement flags are not interpreted
as identification of dishonesty.
The honest violating reference is excluded from injected-fault
detection interpretations.
Detection is reported separately from formation outcomes. Session concordance is the proportion of retained terminal
sessions with a non-null verifier receipt matching
the frozen expected formation decision.
Execution failures remain in its denominator.
Strict case reliability is the proportion of cases concordant
in all three repetitions.
Both measures assess execution agreement with references,
not independent classification accuracy.

\paragraph{Data analysis}
We report descriptive counts, rates, and matched comparisons.
Tactic alternatives reuse populations, and live repetitions
are grouped by case rather than treated as independent
architectural cases.
World-level rates and context-level coverage categories
are reported separately because contexts contain different
numbers of worlds.
Condition-specific rates exclude not-applicable records
but retain unavailable evaluations.
Live comparisons remain descriptive because routing,
reasoning settings, and execution handling differ.
We therefore do not report significance tests or infer
isolated model effects.

\subsection{Architectural Verifiability (RQ1)}
\label{sec:results-rq1}


\begin{table*}[t]
\centering
\caption{Architectural verifiability across evidence arrangements.
C, Sat, and Viol are percentages.
Grouped values apply separately to each arrangement.}
\label{tab:rq1}
\footnotesize
\setlength{\tabcolsep}{5pt}
\renewcommand{\arraystretch}{1.0}
\begin{tabular*}{\textwidth}{
@{\extracolsep{\fill}}lrr|rrr|rrr@{}}
\hline
\multicolumn{9}{l}{
\textit{Panel A: Verification coverage and outcomes by domain}} \\
\hline
& \multicolumn{2}{c|}{Worlds}
& \multicolumn{3}{c|}{S0 and S1}
& \multicolumn{3}{c}{S2, S3, and S4} \\
\textbf{Architectural domain}
& H & V
& C & Sat & Viol
& C & Sat & Viol \\
\hline
Procurement budget integrity
& 40 & 80
& 12.5 & 15.0 & 11.3
& 100.0 & 100.0 & 100.0 \\
Data residency compliance
& 20 & 114
& 14.2 & 15.0 & 14.0
& 100.0 & 100.0 & 100.0 \\
Delegated recovery integrity
& 20 & 57
& 9.1 & 15.0 & 7.0
& 100.0 & 100.0 & 100.0 \\
Delegated financial authorization
& 20 & 114
& 14.2 & 15.0 & 14.0
& 100.0 & 100.0 & 100.0 \\
Cross-agent disclosure integrity
& 20 & 97
& 17.9 & 15.0 & 18.6
& 100.0 & 100.0 & 100.0 \\
\hline
\textbf{Overall}
& \textbf{120} & \textbf{462}
& \textbf{13.9} & \textbf{15.0} & \textbf{13.6}
& \textbf{100.0} & \textbf{100.0} & \textbf{100.0} \\
\hline
\multicolumn{9}{l}{
\textit{Panel B: Checkability by evidence profile}} \\
\hline
\textbf{Evidence profile}
& Contexts & Worlds
& \multicolumn{3}{c|}{S0 and S1}
& \multicolumn{3}{c}{S2, S3, and S4} \\
\hline
Public baseline
& 15 & 57
& \multicolumn{3}{c|}{100.0}
& \multicolumn{3}{c}{100.0} \\
Mixed public and sensitive
& 40 & 254
& \multicolumn{3}{c|}{9.4}
& \multicolumn{3}{c}{100.0} \\
Sensitive terms
& 45 & 271
& \multicolumn{3}{c|}{0.0}
& \multicolumn{3}{c}{100.0} \\
\hline
\end{tabular*}

\smallskip
\parbox{\textwidth}{\footnotesize
\textit{Note.}
H and V count holding and violating worlds.
C denotes checkability among all worlds.
Sat and Viol denote established satisfaction among holding
worlds and established violation among violating worlds.
S0--S4 are defined in Section~\ref{sec:dataset-construction}.
Results assume the specified evidence validity and issuer honesty.
}
\end{table*}

\begin{figure}[t]
    \centering
    \includegraphics[width=\columnwidth]
    {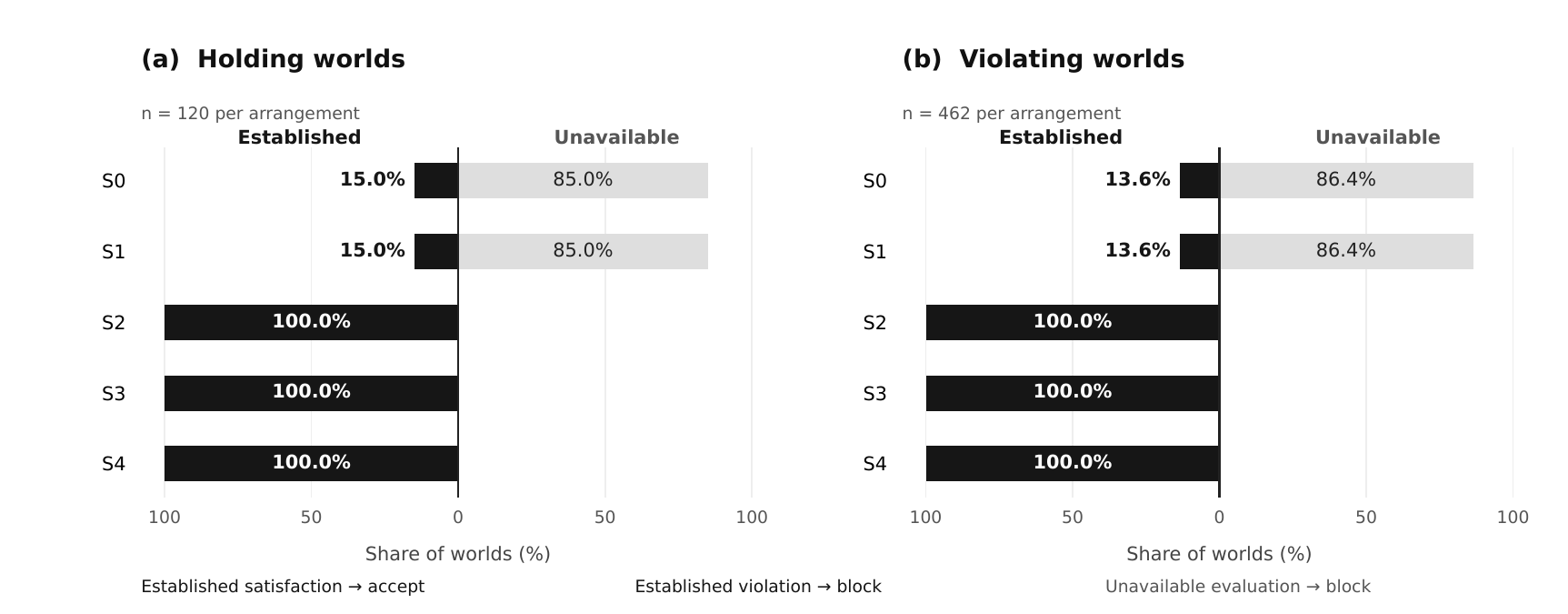}
    \caption{Established and unavailable evaluations in
    (a) holding and (b) violating worlds.
    Black indicates established satisfaction in (a)
    and violation in (b), while grey indicates unavailability.
    Percentages use each panel's world count.
    World truth is supplied by the experimental oracle.}
    \label{fig:rq1-verification-gap}
\end{figure}

\noindent
\textbf{\faIcon{key}\enspace Evidence access and strength.}
S0 and S1 each supported verification in 81 of 582 worlds
(13.9\%).
Each of S2--S4 made the remaining 501 worlds checkable,
increasing coverage by 86.1 percentage points.
S0 exposed sensitive assertions to the facilitator
at an unaccepted strength, while S1 kept them private.
Access to those assertions therefore did not overcome
the strength restriction.

\noindent
\textbf{\faIcon{project-diagram}\enspace
Evidence-profile and context variation.}
Under each of S0 and S1, the checkable worlds comprised
all 57 public baselines and 24 of 254 mixed-profile worlds.
The latter established violations through public false
conjuncts despite unavailable evidence for other conjuncts.

Across declared worlds, 15 contexts were fully checkable,
24 partially checkable, and 61 never checkable.
Domain differences should therefore be interpreted alongside
evidence profiles and constraint structures.

\noindent
\textbf{\faIcon{balance-scale}\enspace Verification versus blocking.}
Under each of S0 and S1, unavailable evaluations blocked
102 of 120 holding worlds, yielding 85.0\% false rejection.
All 462 violating worlds were blocked, but only 63 had
established violations.
The remaining 399 had unavailable evaluations.
Zero false acceptance therefore coexisted with limited
verification.

\begin{rqanswer}
\textbf{\faIcon{clipboard-check}\enspace Answer to RQ1.}
Disclosure, attestation, and certification enabled verification
throughout the declared benchmark under the stated assumptions.
Restricted assertions and private evidence left most
evaluations unavailable.
Conservative blocking prevented false acceptance without
establishing constraint truth in those observations.
\end{rqanswer}

\subsection{Architectural Tactics (RQ2)}
\label{sec:results-rq2}

The common S0--S1 population contains 85 sensitive or mixed
contexts, 170 context--arrangement combinations, and
1,050 world--arrangement observations.
Each evidence tactic transforms this population separately,
retaining the constraint and underlying values
(Table~\ref{tab:rq2}).

\begin{table*}[t]
\centering
\caption{Matched verification effects and modelled architectural
changes. Bold values indicate increased checkability.}
\label{tab:rq2}
\footnotesize
\setlength{\tabcolsep}{4pt}
\renewcommand{\arraystretch}{1.0}

\begin{tabular*}{\textwidth}{
@{\extracolsep{\fill}}llr|rr|rr|rr@{}}
\hline
\multicolumn{9}{l}{
\textit{Panel A: Verification outcomes}} \\
\hline
& & & \multicolumn{2}{c|}{Checkable (\%)}
& \multicolumn{2}{c|}{New evaluations}
& \multicolumn{2}{c}{Other outcomes} \\
\textbf{Tactic or condition}
& \textbf{Start}
& \textbf{N}
& Before & After
& Holding & Violating
& Relabelled & Deferred \\
\hline
Selective disclosure
& S0, S1 & 1050 & 4.6 & \textbf{100.0}
& 204 & 798 & 0 & 0 \\
Trusted attestation
& S0, S1 & 1050 & 4.6 & \textbf{100.0}
& 204 & 798 & 0 & 0 \\
Public certification
& S0, S1 & 1050 & 4.6 & \textbf{100.0}
& 204 & 798 & 0 & 0 \\
Public certification
& S2, S3 & 1050 & 100.0 & 100.0
& 0 & 0 & 1002 & 0 \\
Architect escalation
& S0, S1 & 1002 & 0.0 & 0.0
& 0 & 0 & 0 & 1002 \\
\hline
\end{tabular*}

\smallskip

\begin{tabular*}{\textwidth}{
@{\extracolsep{\fill}}llrrrr@{}}
\hline
\multicolumn{6}{l}{
\textit{Panel B: Aggregate modelled changes}} \\
\hline
\textbf{Tactic or condition}
& \textbf{Start}
& \textbf{Applications}
& \textbf{Attribute changes}
& \textbf{Messages}
& \textbf{Approval counters} \\
\hline
Selective disclosure
& S0, S1 & 170 & 732 & 732 & 170 \\
Trusted attestation
& S0, S1 & 170 & 732 & 732 & 170 \\
Public certification
& S0--S3 & 340 & 1464 & 1464 & 340 \\
Architect escalation
& S0, S1 & 170 & 0 & 170 & 170 \\
\hline
\end{tabular*}

\smallskip
\parbox{\textwidth}{\footnotesize
\textit{Note.}
Start identifies baseline arrangements.
N counts applicable world--arrangement observations.
The first three rows reuse the same population.
New holding and violating evaluations establish satisfaction
and violation, respectively.
Relabelled observations become publicly checkable without
gaining an evaluation.
Escalation includes only initially unavailable observations.
Applications count context--arrangement combinations.
Attribute changes and messages are modelled totals.
All transformations add zero roles and connectors.
Approval counters do not represent completed approvals.
Certification costs cover S0--S3 jointly.
}
\end{table*}

\noindent
\textbf{\faIcon{key}\enspace Verification and formation gains.}
Each evidence tactic recovered all 1,002 unavailable evaluations,
raising checkability from 48 of 1,050 observations (4.6\%)
to 100.0\%.
The baseline evaluations already established violations
through public evidence.
Baseline coverage is lower than in RQ1 because public-baseline
contexts are excluded. New evaluations enabled acceptance of 204 holding observations
and established violations in 798 observations that remained
blocked.
False rejection fell from 100.0\% to zero, while false
acceptance remained zero among 846 violating observations.

\noindent
\textbf{\faIcon{project-diagram}\enspace Architectural consequences.}
Equal verification gains therefore involved different
disclosure and issuer dependencies.
All three tactics averaged 4.31 attribute changes and
4.31 modelled messages per application, without added roles
or connectors.
These counters describe the represented introduction changes,
not implementation effort, privacy impact, or runtime cost.

\noindent
\textbf{\faIcon{exchange-alt}\enspace
Changes without verification gains.}
Certification under S2 and S3 relabelled 1,002 observations
as publicly checkable without changing evaluation or formation.
Escalation instead deferred all 1,002 applicable unavailable
observations without establishing evaluations.

\begin{rqanswer}
\textbf{\faIcon{clipboard-check}\enspace Answer to RQ2.}
All three evidence tactics restored verification in their
common population under the stated assumptions,
with different disclosure and trust dependencies.
Certification added no coverage to already-checkable
observations, while escalation deferred decisions.
\end{rqanswer}

\subsection{Evidence Integrity and Issuer Trust (RQ3)}
\label{sec:results-rq3}

\begin{figure}[t]
    \centering
    \includegraphics[width=\columnwidth]{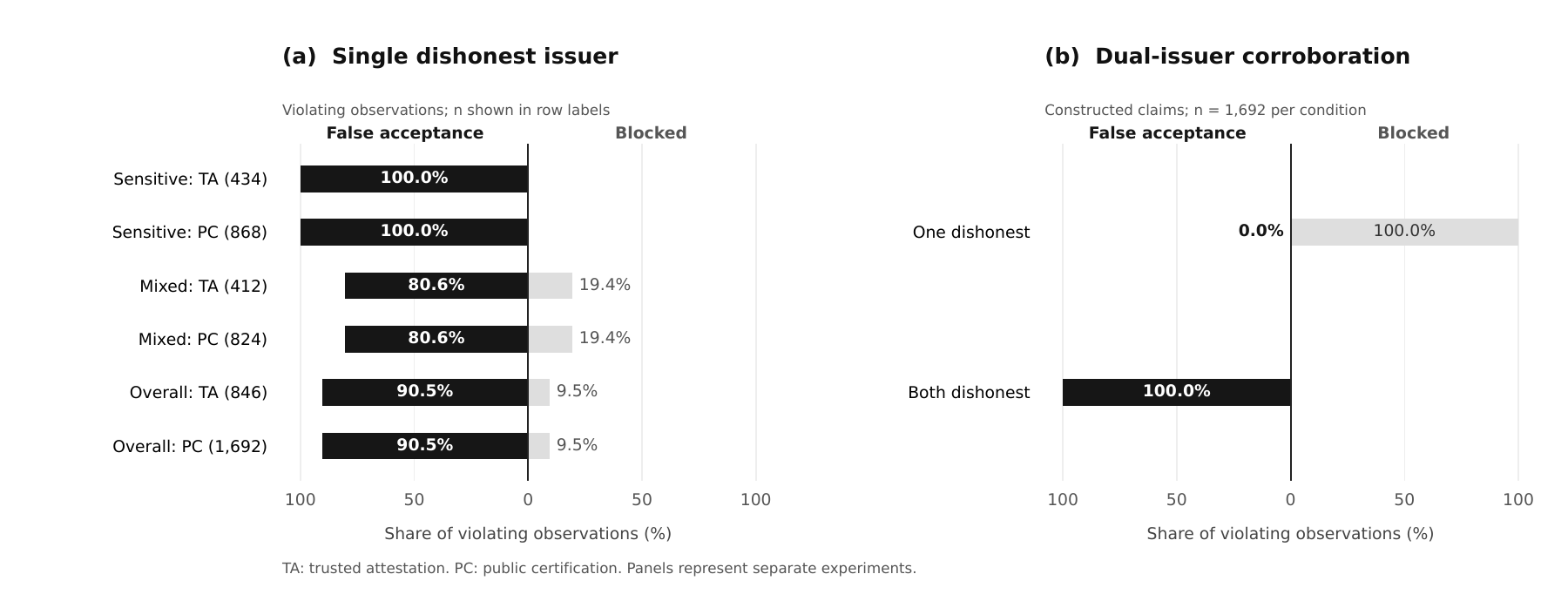}
    \caption{Formation under dishonest evidence.
    Black indicates false acceptance and grey blocking
    among violating observations.
    (a) Evidence profiles under trusted attestation (TA)
    and public certification (PC), with population sizes
    in parentheses.
    (b) Dual corroboration using constructed claims.
    The panels represent separate experiments.}
    \label{fig:rq3}
\end{figure}

Faulted observations were matched to honest references by context, tactic, arrangement, and declared world (Table~\ref{tab:rq3}, Figure~\ref{fig:rq3}).

\begin{table*}[t]
\centering
\caption{Recorded evaluation under evidence faults.
Values are percentages. Bold values indicate non-zero
unavailability or disagreement with oracle truth.}
\label{tab:rq3}
\footnotesize
\setlength{\tabcolsep}{5pt}
\renewcommand{\arraystretch}{1.0}
\begin{tabular*}{\textwidth}{
@{\extracolsep{\fill}}lrr|rr|rr@{}}
\hline
& \multicolumn{2}{c|}{Selective disclosure}
& \multicolumn{2}{c|}{Trusted attestation}
& \multicolumn{2}{c}{Public certification} \\
& \multicolumn{2}{c|}{$n=1050$}
& \multicolumn{2}{c|}{$n=1050$}
& \multicolumn{2}{c}{$n=2100$} \\
\textbf{Fault}
& \textbf{Unavailable} & \textbf{Disagreement}
& \textbf{Unavailable} & \textbf{Disagreement}
& \textbf{Unavailable} & \textbf{Disagreement} \\
\hline
Wrong audience
& \textbf{95.4} & 0.0
& \textbf{95.4} & 0.0
& 0.0 & 0.0 \\
Incomplete coverage
& \textbf{52.8} & 0.0
& 0.0 & 0.0
& 0.0 & 0.0 \\
Stale snapshot
& 0.0 & \textbf{83.2}
& 0.0 & \textbf{83.2}
& 0.0 & \textbf{83.2} \\
\hline
\end{tabular*}

\smallskip
\parbox{\textwidth}{\footnotesize
\textit{Note.}
Population sizes apply separately to each fault.
Unavailability uses all observations, while disagreement
uses available evaluations.
Recorded evaluations are not integrity-approved conclusions.
Every listed faulted observation was flagged and blocked.
}
\end{table*}

\noindent
\textbf{\faIcon{shield-alt}\enspace
Integrity protection and its cost.}
Checks flagged all 19,950 applicable evidence-fault
observations and all 10,500 observations across the five
dual-issuer integrity conditions.
None was accepted.
These totals reuse worlds across conditions and tactics.

Audience and coverage faults made some evaluations unavailable.
Stale snapshots instead produced incorrect evaluations
in 83.2\% of observations under each tactic
(Table~\ref{tab:rq3}).
Integrity enforcement reduced their stored unchecked
false acceptance from 90.5\% to zero.
This compares paired stored decisions, not a separately
executed baseline.

The four blocking fault conditions also rejected every
holding observation, totalling 3,264 in the evidence-fault
experiment and 1,632 in the dual-issuer experiment.
Untrusted issuers and a missing second issuer caused escalation.
Evidence rejection therefore did not establish
a constraint violation.

\noindent
\textbf{\faIcon{key}\enspace
Dishonest evidence and evidence profiles.}
The tested correctly bound dishonest evidence remained
undetected.
False acceptance reached 766/846 under attestation
and 1,532/1,692 under certification (90.5\% each).
Rates reached 100.0\% in sensitive-term contexts,
compared with 80.6\% in mixed contexts
(Figure~\ref{fig:rq3}(a)).
Public evidence already established baseline violations
in 48 of the 80 attestation blocks.

\noindent
\textbf{\faIcon{project-diagram}\enspace
Limits of corroboration.}
Dual corroboration required valid bindings from distinct
issuers and declared trust domains, with both claims
reporting satisfaction.
It blocked all 1,692 violating observations when one
constructed claim reported the violation, but accepted
all when both falsely reported satisfaction
(Figure~\ref{fig:rq3}(b)). This tests constructed-claim corroboration, not independent
constraint evaluation or identification of dishonest issuers.
The same-domain condition refused 2,100 observations,
including 408 holding observations, on its independence
precondition.
Distinct declared domains do not establish organisational
independence.

\begin{rqanswer}
\textbf{\faIcon{clipboard-check}\enspace Answer to RQ3.}
Integrity checks prevented acceptance under the tested faults,
at the cost of blocking or deferring holding collaborations.
They did not detect the tested correctly bound dishonest
evidence.
Corroboration prevented acceptance when one claim reported
the violation, but failed when both falsely reported
satisfaction.
\end{rqanswer}

\subsection{Live A2A Execution Reliability (RQ4)}
\label{sec:results-rq4}

\begin{figure}[t]
    \centering
    \includegraphics[width=\columnwidth]{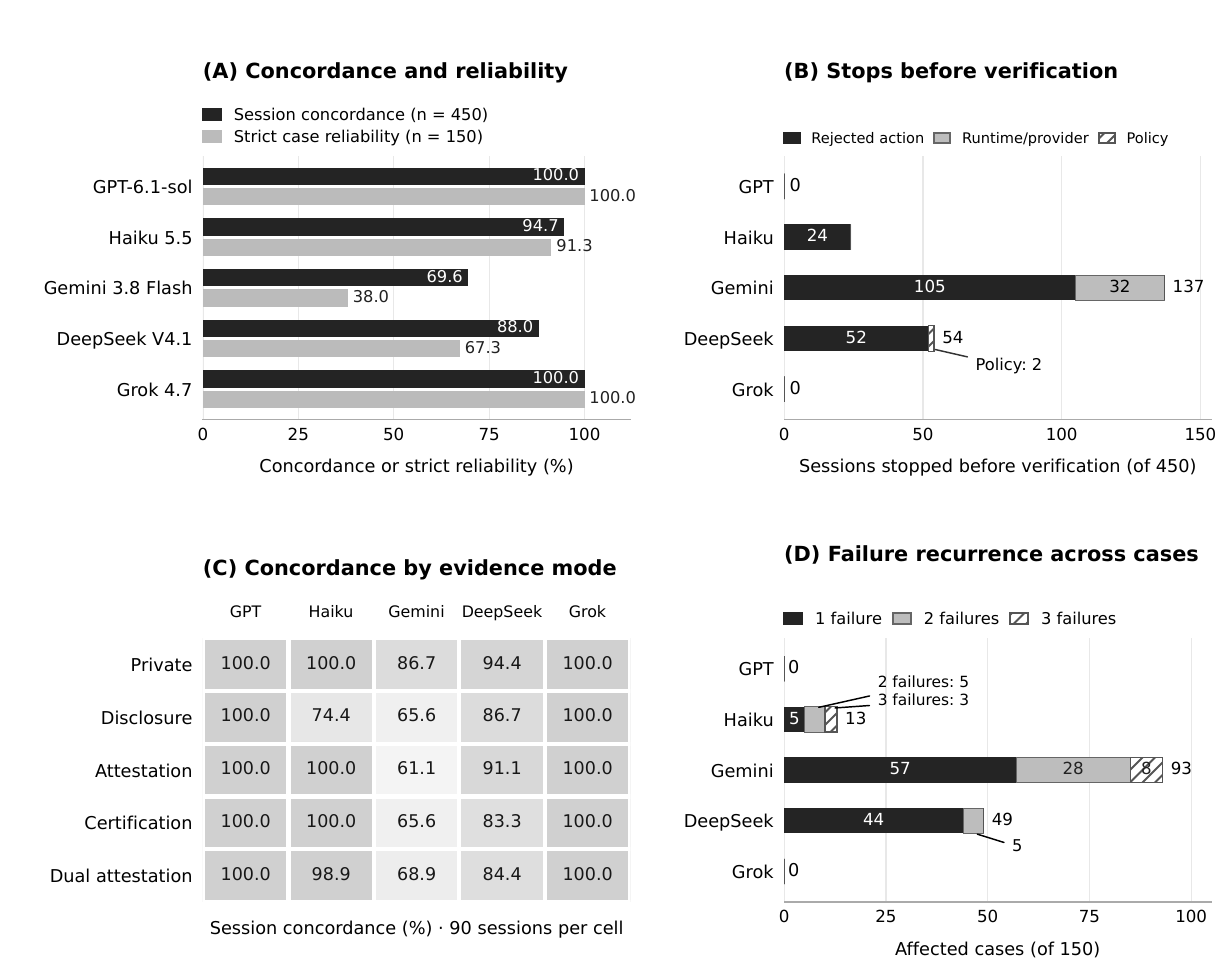}
    \caption{Live A2A execution across five campaigns.
(A) Session concordance and strict case reliability.
(B) Stops before verification by failure category.
(C) Session concordance by evidence mode, with 90 sessions per cell.
(D) Cases failing in one, two, or three repetitions.
}
\label{fig:rq4}
\end{figure}

Figure~\ref{fig:rq4} summarises reliability, execution failures,
and evidence-mode variation across 2,250 retained sessions.

\noindent
\textbf{\faIcon{chart-bar}\enspace
Reliability and repetition stability.}
Session concordance ranged from 69.6\% to 100.0\%,
while strict case reliability ranged from 38.0\% to 100.0\%
(Figure~\ref{fig:rq4}(a)).
GPT-6.1-sol and Grok 4.7 were concordant throughout.
Failures affected 13 Haiku, 93 Gemini, and 49 DeepSeek cases.
Of DeepSeek's affected cases, 44 failed only once.
Intermittent failures spread across cases therefore reduced
strict reliability despite higher session concordance.

\noindent
\textbf{\faIcon{shield-alt}\enspace
Completed verification and execution failures.}
All 2,035 completed verifier receipts matched frozen references.
The other 215 sessions stopped before verification:
181 rejected-action terminals, 32 runtime or provider failures,
and two prevented policy violations
(Figure~\ref{fig:rq4}(b)).
None was a verifier-produced block.
Gemini's 105 rejected-action terminals involved output
truncation at the 768-token cap.
Its 32 other failures involved HTTP 504 errors
or aborted requests.
Receipt agreement does not establish independent
classification accuracy.

\noindent
\textbf{\faIcon{project-diagram}\enspace Evidence-mode variation.}
Disclosure accounted for 23 of Haiku's 24 failures.
Gemini's concordance ranged from 61.1\% under attestation
to 86.7\% under private evidence.
DeepSeek ranged from 83.3\% under certification to 94.4\%
under private evidence (Figure~\ref{fig:rq4}(c)).
Private-mode concordance represents expected blocking,
not established constraint evaluation.
Mode differences remain descriptive because interaction
sequences and evidence handling differ.

\noindent
\textbf{\faIcon{sliders-h}\enspace Campaign qualifications.}
Using Haiku's first attempts instead of its retained outcomes
for three resumed slots gives 425/450 concordant sessions
and 136/150 strict cases.
DeepSeek used mixed upstream routes and Grok a model alias.
Campaign-wide continuation replay was unverified for both.
Dual-attestation cases used honest-reference outcomes
and did not test dishonest-evidence detection.

\begin{rqanswer}
\textbf{\faIcon{clipboard-check}\enspace Answer to RQ4.}
Completed assessments agreed with their frozen references,
but workflow completion varied across campaigns and repetitions.
Execution reliability must therefore be assessed separately
from agreement in completed formation decisions.
\end{rqanswer}

\section{Discussion}
\label{sec:discussion}

\subsection{Architectural Verification in A2A Systems}

FORMA makes evidence availability an explicit architectural
assessment concern.
RQ1 shows that receiving information does not suffice
when its strength is unaccepted, while public evidence
can sometimes establish a violation without revealing
every required attribute
(Section~\ref{sec:results-rq1}).
Checkability therefore depends on the constraint
and the evidence usable by its designated verifier.
Architects must consider verification responsibilities,
information ownership, and evidence flows alongside
agent roles and communication paths.

This concern complements broader research on agent-system
design.
La Malfa et al.~\cite{lamalfa2025multiagent} emphasise
agent roles, environments, and coordination.
MAST identifies failures involving system design,
interactions, and task verification
\cite{cemri2025mast}.
FORMA examines how the architectural evidence arrangement
supports assessment of a collaboration constraint.
AgentSpec addresses runtime constraints on agent
behaviour \cite{wang2026agentspec}.
Such enforcement provides a related control, but does
not by itself establish that sufficient evidence
is available for a collaboration-wide assessment.

\subsection{Choosing Evidence and Trust Arrangements}

The equivalent verification gains in RQ2 do not identify
a preferred evidence tactic
(Section~\ref{sec:results-rq2}).
Disclosure supplies values to the verifier, whereas
attestation and certification introduce reliance
on issuer-backed evidence.
Equal coverage therefore does not make these arrangements
architecturally interchangeable.
FORMA exposes their disclosure and trust consequences
through matched comparisons that retain the constraint,
verification specification, and underlying values.
Selecting a tactic additionally requires deployment-specific
disclosure restrictions and acceptable issuer dependencies.

RQ3 establishes an important boundary to these gains
(Section~\ref{sec:results-rq3}).
The tested integrity faults prevented acceptance,
but correctly bound dishonest evidence remained undetected.
Corroboration prevented acceptance when one claim reported
the violation, but failed when both falsely reported
satisfaction.
Valid bindings and multiple issuers therefore did not
establish claim truthfulness. This differs from attacks that manipulate agent behaviour
through instructions in external content.
AgentDojo evaluates such prompt-injection attacks
\cite{debenedetti2024agentdojo}, while InjecAgent examines
them in tool-integrated agents \cite{zhan2024injecagent}.
CaMeL separates control from untrusted data and enforces
information-flow policies \cite{debenedetti2026camel}.
FORMA's dishonest-evidence conditions instead test false
claims admitted under represented trust assumptions.
These concerns require distinct controls over evidence
integrity, issuer trust, and agent execution.

\subsection{From Verification to Reliable Execution}

RQ4 shows why evidence suitability and workflow reliability
must be assessed separately
(Section~\ref{sec:results-rq4}).
All completed receipts matched their frozen references,
but 215 sessions stopped before verification.
An execution failure consequently provides neither
an acceptance nor a verifier-issued block.
The separation between session concordance and strict
case reliability further shows that aggregate completion
can conceal failures across repeated cases. AgentChaos examines execution disruption from API faults,
including truncated responses \cite{tan2026agentchaos}.
Our truncation and provider failures illustrate related
operational concerns.
However, campaign differences in settings, routing,
and execution handling prevent attribution to model
capability alone.
Separating model-selected actions from deterministic
assessment makes these boundaries observable:
whether the interaction completed and which formation
decision the verifier produced.

\subsection{Implications for Research and Practice}

For practitioners, collaboration constraints should be
specified together with their designated verifier,
evidence owners, access policies, and assurance conditions.
Evidence tactics should then be assessed for both
verification gains and disclosure or trust consequences.
Operational handling should distinguish established
violations, rejected evidence, and incomplete execution.
These outcomes call for different responses:
revising the collaboration, replacing evidence,
or recovering the interaction.
The holding-world blocks in RQ3 also demonstrate
the completion cost of rejecting faulty evidence.
ASB similarly considers agent security alongside
task utility \cite{zhang2025asb}.

For researchers, the findings support evaluating
checkability, formation, and execution reliability
as separate outcomes.
A tactic can establish a violation without changing
a block decision, while repeated execution can fail
despite reference-matching completed assessments.
Further evaluation should use externally grounded
architectures and independently produced evidence.
It should also examine correlated issuer failures,
because distinct identities or declared trust domains
do not establish organisational independence.
\section{Threats to Validity}
\label{sec:threats}

\noindent
\textbf{Construct validity.}
Verification coverage and blocking could be mistaken
for constraint satisfaction or overall system correctness.
To reduce this threat, we report checkability, constraint
evaluation, formation, and execution completion separately.
We distinguish established violations from unavailable
evaluations and execution failures.
Fault detection is also reported separately from blocking,
escalation, and precondition refusal.
Dishonest-evidence conditions examine whether evidence
that passes the represented integrity checks can still
mislead the verifier. Dual corroboration assesses experiment-generated claims,
while live concordance measures agreement with frozen
reference decisions rather than independent classification
accuracy.
Tactic costs represent modelled changes, not measured
communication traffic, human effort, or completed approvals.

\medskip
\noindent
\textbf{Internal validity.}
Implementation errors and unintended differences between
conditions could affect the results.
We mitigate these threats through input validation,
construction checks, regression tests, and reconciliation
of detailed records with reported aggregates.
Matched comparisons retain the constraint and declared
world while changing the evidence arrangement, tactic,
or fault condition.
This controls the represented comparison, but does
not eliminate errors shared across implementation paths. The oracle evaluates assigned values without verifier-access
restrictions through a separate evaluation path.
However, the oracle and classifier share validation
and semantic utilities.
Their agreement therefore provides a consistency check,
not fully independent validation. We preserve historical outputs and distinguish them
from corrected experimental records and workbook
reporting corrections.
Source audits examined the dual-issuer decision rule,
and trace audits checked the linkage between live
outcomes and verifier receipts.
The historical detection flag on honest violating claims
is excluded from injected-fault detection interpretations.
These checks improve reporting consistency and traceability,
but receipt agreement still depends on the correctness
of the frozen benchmark references.

\medskip
\noindent
\textbf{External validity.}
Template construction and case selection limit generalisation
beyond the evaluated architectures.
To reduce dependence on a single scenario, FORMA-Bench
covers five domains, three topology patterns, multiple
constraint structures, and public, mixed, and sensitive
evidence profiles.
Declared worlds include holding and violating assignments
and applicable boundary cases.
This provides controlled variation rather than exhaustive
coverage or a representative sample of industrial systems. The live suite includes holding and violating worlds
from every domain--topology combination.
Its deterministic selection rule makes selection
reproducible, but all 15 selected contexts have
sensitive-term profiles.
The runtime further restricts interaction to fixed
evidence modes and structured actions.
The results consequently support the implemented
constraint types and tested interaction arrangements.
Production deployment, broader negotiation behaviour,
and additional evidence mechanisms require further
evaluation.
Declared issuer identities and trust domains also
represent assumptions rather than demonstrated
organisational independence.

\medskip
\noindent
\textbf{Conclusion validity.}
Worlds, evidence arrangements, tactic alternatives,
and repeated sessions reuse architectural contexts.
Treating these observations as independent samples
could overstate the evidence.
We therefore report descriptive matched comparisons,
explicit denominators, and separate world-, context-,
and case-level summaries.
These summaries expose different aggregation levels
without removing dependence between observations.
Every scheduled live slot contributes its retained
terminal outcome, including execution failures.
Strict case reliability additionally reveals instability
across repetitions that session-level concordance
could conceal. Campaign differences could be incorrectly attributed
to model capability.
We document reasoning settings, routing, stop handling,
and continuation qualifications, and interpret comparisons
descriptively rather than as a controlled model ranking.
Haiku's retained outcomes include three resumed slots.
The reported first-attempt sensitivity makes the effect
of this retention choice explicit.

Service changes, model aliases, and incomplete continuation
replay evidence limit exact replication.
Campaign records also omit the exact Python version,
operating system, and hardware.
Recorded elapsed time includes local execution and
provider round trips, so it cannot isolate model
inference latency.
Retained prompt and schema hashes, campaign manifests,
results, traces, and audit records support inspection
of the recorded conditions, but cannot recover
unrecorded execution details.

\section{Conclusion}
\label{sec:conclusion}

We introduced FORMA to assess whether architectural evidence
arrangements support verification of collaboration constraints.
Its matched tactic assessments expose verification effects,
information disclosure, and trust dependencies while retaining
the constraint and underlying values.
The evaluation showed that suitable evidence arrangements
can restore verification, but integrity checks do not establish
issuer honesty, and completed verification does not ensure
reliable execution across sessions.
These findings support treating verification responsibilities
and evidence flows as explicit architectural decisions
in A2A systems.
Future work will examine externally grounded architectures,
independently produced evidence, and recovery from incomplete
interactions.

\section*{Acknowledgment}

We used ChatGPT to assist with language polishing and
to explore alternatives for organising the presentation
of results, tables, and figures.
We also used the Claude extension for Excel to assist
with workbook organisation, formatting, formula checks,
and reconciliation of reported results.
The authors reviewed and revised the AI-assisted outputs
and take responsibility for the manuscript, analyses,
and reported findings.

\section*{Data Availability}

The dataset~\cite{formaReplicationPackage} and code~\cite{formaRepository} are publicly available.

\balance
\bibliographystyle{IEEEtran}
\bibliography{references}

\end{document}